\documentclass[sigconf,nonacm]{acmart}

\usepackage{amsmath}
\usepackage{algorithm}
\usepackage{algorithmic}
\usepackage{graphicx}
\usepackage{multirow}
\usepackage{makecell}
\usepackage{booktabs}
\usepackage[normalem]{ulem}
\usepackage{cleveref}
\usepackage{comment}
\usepackage{xcolor}
\usepackage{enumitem}

\newcommand{\newsparse}{PSR}
\newcommand{\ouralgo}{HPE}
\newcommand{\ourarch}{HPPC}

\setcopyright{none}
\usepackage[normalem]{ulem}

\usepackage{etoolbox}
\makeatletter
\newcount\preprintNamesLeft
\patchcmd{\@typeset@author@bx}{\@currentauthors}{%
  {\preprintNamesLeft=0\relax
   \def\par{%
     \ifnum\preprintNamesLeft=0
       \endgraf\preprintNamesLeft=6\relax 
     \else
       \quad
     \fi
     \advance\preprintNamesLeft by -1\relax}%
   \@currentauthors}}%
  {}{\PackageWarning{preprint}{Author layout patch failed}}
\makeatother

\begin{document}

\title{Selective Partial Sum Reuse for Bit-Sliced Matrix Multiplication}

\vspace{5pt}
\author[Nagahara, Nakamori, et~al.]{%
  Yuta Nagahara*, Takuto Nakamori*,
  Yuki Ichikawa, Hikari Otsuka, Tatsuya Kaneko, Thiem Van Chu, Masato Motomura, Daichi Fujiki}

\thanks{\textsuperscript{*}Yuta Nagahara and Takuto Nakamori contributed equally to this work.}

\affiliation[obeypunctuation=true]{%
  \vspace{5pt}
  \institution{Institute of Science Tokyo},
  \city{Yokohama},
  \country{Japan}\\[5pt]
}

\email{\{nagahara.yuta, nakamori.takuto, ichikawa.yuki, otsuka.hikari, kaneko, motomura, dfujiki\}@artic.iir.isct.ac.jp, thiem@ict.eng.isct.ac.jp}





\begin{abstract}
Bit-slicing for GEMM computation has become a widely adopted
technique for accelerating quantized DNNs, replacing costly
integer multiplications with lightweight shift-and-add operations
and naturally exposing bit-level sparsity.
However, bit-level sparsity alone typically eliminates
only about half of the additions.
Although prior studies have attempted to go beyond this limit
through \emph{comprehensive reuse} of partial sums across all
exposed bit-vector patterns, this approach requires 
costly routing or exponentially growing lookup tables,
limiting scalability under practical hardware budgets.

To overcome this limitation, we shift from comprehensive reuse
to \emph{selective reuse}, which retains only a compact set of
high-contribution recurring patterns, termed hot patterns.
We realize this principle through an algorithm--architecture
co-design framework consisting of Hot Pattern Encoding (HPE)
and Hot Pattern Precompute Caching (HPPC).
HPE constructs a budgeted set of hot patterns while accounting
for pattern overlap and encodes their dependency-ordered
definitions and reuse locations.
HPPC consumes this representation to materialize and cache
the selected pattern sums on chip and reuse them through
lightweight direct lookups on a shared datapath.
By decoupling reuse-scope size from pattern-cache capacity,
the framework enables fine-grained performance--resource
tradeoffs while preserving substantial reuse benefits.
Across the evaluated LLM weight GEMMs, HPPC achieves
geometric-mean speedups of 1.32$\times$ and 1.38$\times$
over state-of-the-art dependency-based and LUT-based
accelerators, respectively.
\end{abstract}

\maketitle
\section{Introduction}

The significant performance scaling in deep neural networks (DNNs) has amplified the computational burden of the core workload, General Matrix Multiplication (GEMM). As model sizes grow, inference operations quickly become \textit{compute-bound}, exacerbated by the cubic scaling of computation versus the quadratic scaling of memory traffic with respect to matrix size. To alleviate this arithmetic burden, modern DNN deployment pipelines commonly employ integer quantization (e.g., int8/int4) ~\cite{Qserve,liu2025spinquant,gptq2023,omniquant,gemma4-e2b}. 

\begin{figure}[t]
    \centering
    \includegraphics[width=1.0\linewidth]{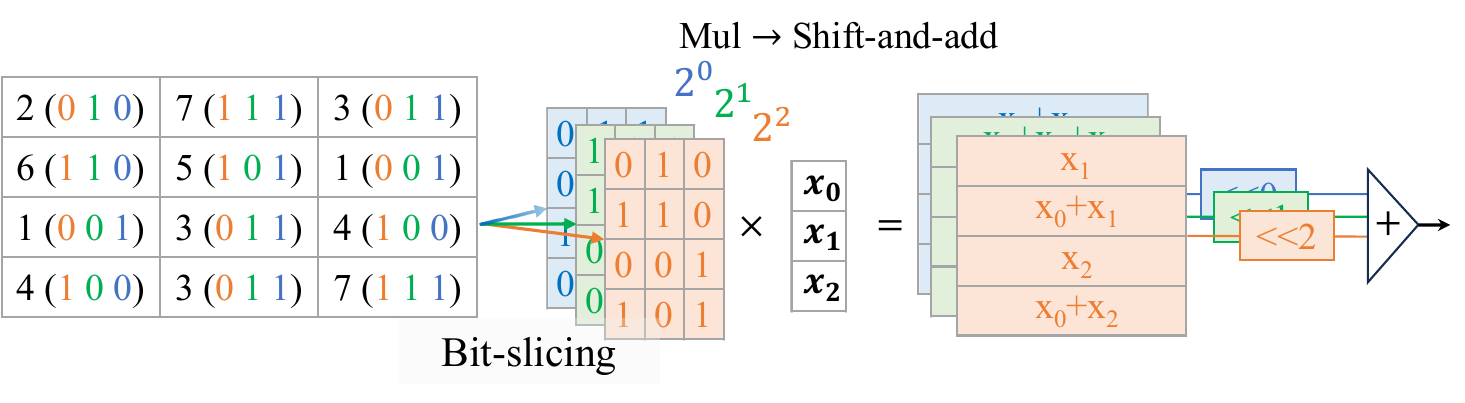}
    \vspace{-6mm}
    \caption{Bit-sliced GEMM exposes bit-level sparsity and
replaces integer multiplication with shifts and additions.}
    \label{fig:general}
    \vspace{-6mm}
\end{figure}

Building on quantization, recent research has advanced toward bit-slicing accelerators~\cite{bbs,Bit-Pragma,Bit-Tactical,Distilling,Laconic,BitWave}, replacing costly integer multiplications with sequences of lightweight shift-and-add operations. These architectures leverage bit-level sparsity, which is achieved by decomposing a weight matrix into binary matrices by its values' bit position, allowing the hardware to skip additions corresponding to zero bits (Fig.~\ref{fig:general}). 
While this approach significantly reduces computation, its benefit is fundamentally bounded by the available zero-bit sparsity, which is typically around 50\% under standard two’s complement encoding ~\cite{bbs}.

To overcome this inherent limitation, we focus on a broader optimization opportunity beyond bit-level sparsity, namely Partial Sum Reuse (\newsparse).
\newsparse\ fundamentally extends bit-level sparsity by eliminating redundant additions through the \textit{reuse of previously computed partial sums} among rows in a binary matrix that share in part an identical bit pattern. 
For instance, given~\mbox{$
  \left(\begin{smallmatrix}
    0 & \textcolor{red}{1} & \textcolor{red}{1} \\
    1 & \textcolor{red}{1} & \textcolor{red}{1} \\
      & \cdots &
  \end{smallmatrix}\right)
  \cdot
  \left(\begin{smallmatrix} x_0 \\ x_1 \\ x_2 \end{smallmatrix}\right)
$}, a partial sum $x_1+x_2$ can be directly reused when calculating
$x_0+\underline{x_1+x_2}$.
If this partial sum is memoized, subsequent encounters with this partial bit pattern trigger a fast lookup, entirely bypassing the need for recomputation. By effectively exploiting the repetition of patterns across bit-vectors, \newsparse\ offers a significant opportunity to break the $\sim$50\% operation reduction ceiling imposed by standard bit-level sparsity.

\begin{figure}[t]
    \centering
    \includegraphics[width=1.0\linewidth]{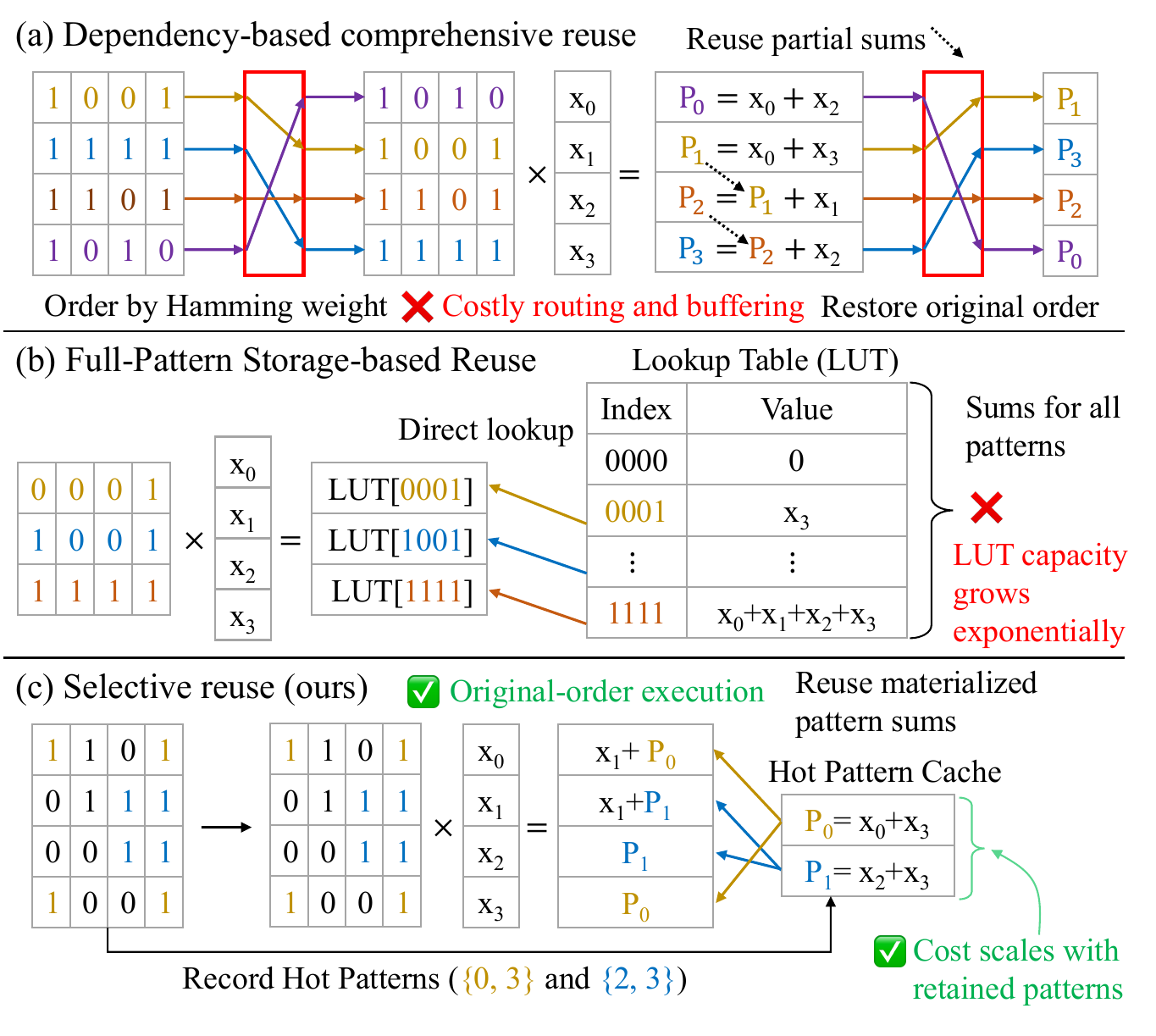}
    \vspace{-6mm}
    \caption{Comparison of comprehensive and selective partial-sum reuse:
(a) dependency-based reuse, (b) full-pattern storage-based reuse, and (c) our selective reuse with a compact hot-pattern cache.}
    \vspace{-6mm}
    \label{fig:methods}
\end{figure}

While prior work has attempted to embody \newsparse, it struggles to achieve scalability.
Dependency-based reuse approaches (Fig. \ref{fig:methods}(a)), represented by Transitive Array~\cite{transarray}, seek reuse opportunities by arranging bit-vectors by their Hamming weights, allowing each bit-vector to derive its result from its prefix via sorting and residual accumulation. 
Although effective in principle, maintaining this execution order requires costly permutation networks and buffers.
Alternatively, full-pattern storage-based reuse methods (Fig. \ref{fig:methods}(b)), represented by LUT Tensor Core~\cite{LUTCore}, precompute and reuse partial sums covering the bit-vector pattern space through a lookup table. However, the required storage capacity grows exponentially with the bit-vector length.

The limited scalability constrains the size of their \emph{reuse scope}, a tiled slice in the input matrix within which partial results are computed and reused. 
A larger reuse scope exposes more cross-bit-vector reuse opportunities and reduces the relative overhead of per-scope setup for \newsparse{} (e.g., permutation or LUT setup).
However, hardware budgets force existing designs to limit their scope size, increasing the number of setup rounds while reducing the reuse opportunities in each scope.  
The increase in setup rounds incurs more data movement and intermediate-result handling, in addition to setup overheads, leading to limited compute utilization and effective throughput.



A fundamental cause of this scalability limitation is the attempt to support reuse across \uline{all bit-vector patterns} exposed within each reuse scope. 
We therefore move from \emph{comprehensive reuse} 
to \emph{selective reuse}, which supports reuse only for \uline{selected patterns} in the same scope (Fig.~\ref{fig:methods}(c)).
Indeed, we observe that a small subset of frequently recurring
patterns accounts for a substantial fraction of the achievable
computation reduction, as discussed in Sec.~\ref{subsec:motivation}.
We refer to these high-contribution recurring patterns as \emph{hot patterns}. This observation suggests that retaining only the partial sums associated with these hot patterns can provide substantial reuse benefits even under limited resources. 
This also brings architectural advantages: since it relaxes the tight coupling between reuse scope size and hardware cost, the reuse mechanisms can be flexibly fine-tuned to the available hardware budget, making it useful for platforms with variable resource constraints such as FPGAs.

To realize this selective-reuse principle under practical
hardware budgets, we propose a coordinated algorithm--architecture
framework consisting of Hot Pattern Encoding (HPE) and Hot Pattern
Precompute Caching (HPPC).
At the algorithm level, HPE constructs a budgeted set of hot
patterns while accounting for pattern overlap and organizing
their dependencies for efficient materialization.
HPE then encodes the pattern definitions and rewritten bit-rows
into a compact representation for hardware execution.

At the hardware level, HPPC consumes this representation to
materialize and cache the selected hot-pattern sums and reuse
them through lightweight direct lookups.
This execution flow avoids global reordering and exhaustive
pattern enumeration, while keeping the cost of the reuse
mechanism tied to the pattern budget rather than the full
pattern space.
The resulting co-design enables large reuse scopes to be
processed in fewer rounds, improving compute utilization
and effective throughput across varying hardware budgets.



The contributions of this paper are summarized as follows:

\begin{itemize}
    \item This work identifies that comprehensive reuse tightly
    couples reuse scope size with rapidly increasing hardware cost,
    and introduces selective reuse based on the observation that
    a small set of hot patterns captures a substantial fraction
    of the achievable computation reduction.

    \item \ouralgo{} constructs a budgeted set of hot patterns
    with a hardware-friendly dependency structure using
    window-based candidate search, and encodes the pattern
    definitions and rewritten bit-rows into a compact
    representation for efficient hardware execution.

    \item \ourarch{} materializes and caches the selected
    hot-pattern sums and reuses them through lightweight direct
    lookups on a shared datapath.
    The resulting algorithm--architecture co-design enables
    fine-grained performance--resource trade-offs across
    varying hardware budgets.

    \item An RTL implementation and evaluations on synthetic
    matrices and weights from Gemma3, Qwen3, and Gemma4 E2B
    demonstrate the scalability and tunability of the proposed
    framework, achieving geometric-mean speedups of
    1.32$\times$ and 1.38$\times$ over the dependency-based and full-pattern storage-based reuse baselines.
\end{itemize}

\section{Related Work and Motivation}

\subsection{Quantized Bit-Sliced GEMM}

Integer quantization is now widely adopted for efficient DNN inference~\cite{Qserve,liu2025spinquant,gptq2023,omniquant}. Building on this low-bit quantization, bit-sliced GEMM decomposes quantized operands into binary matrices corresponding to their bit positions and replaces integer multiplications with lightweight shift-and-add operations (Fig.~\ref{fig:general}). This transformation enables hardware-efficient implementation for exact arithmetic, introducing no additional approximation beyond quantization.

The resulting binary representation naturally exposes bit-level sparsity, allowing additions associated with zero bits to be omitted~\cite{bbs,Bit-Pragma,Bit-Tactical,Distilling,Laconic,BitWave}. Prior accelerators report approximately 50--60\% fewer additions by exploiting this property~\cite{bbs,BitWave}. However, bit-level sparsity exploits only individual zero bits and does not capture repeated patterns across different rows of a bit-sliced binary matrix (i.e., bit-vectors) or inputs. This limitation sets a performance ceiling and motivates more general forms of reuse.

\subsection{Architectural Constraints of Existing PSR}

To go beyond the computation reduction provided by bit-level sparsity, prior works exploit repeated partial sums shared across bit-vectors. Unlike general bit-level sparsity, which eliminates only operations associated with zero bits, PSR can remove redundant additions among nonzero bit patterns, enabling further computation reduction. This makes PSR a promising direction for accelerating bit-sliced GEMM.

On the other hand, existing PSR architectures face scalability limitations in expanding their \textit{reuse scopes} because they pursue \emph{comprehensive reuse}, which seeks to exploit partial-sum reuse across all bit-vector patterns within each scope. Expanding the scope requires reuse mechanisms to scale superlinearly, rapidly increasing data-movement or storage costs. Hardware budgets thus force smaller scopes, limiting cross-bit-vector reuse opportunities and requiring more processing rounds for the same matrix region. These additional rounds incur repeated operand fetches, intermediate-result handling, and setup overhead, reducing PE utilization and effective throughput.


\subsubsection{Dependency-based Reuse} 
Dependency-based reuse reduces computation by deriving each bit-vector result from a previously computed partial sum and a residual, rather than recomputing it from scratch. Transitive Array~\cite{transarray}, a representative dependency-based approach, looks for bit-vectors in a binary matrix that share part of the same bit pattern. As shown in Fig.~\ref{fig:methods}(a), when a bit-vector contains a pattern whose result has already been computed, the corresponding result (e.g., $P_1$) is reused as a partial sum for another bit-vector (e.g., $P_2=P_1+x_1$). To expose these dependencies, all bit-vectors are arranged in a specific order so that smaller patterns are processed before larger ones, enabling subsequent results to be derived through residual accumulation.

\textit{Limitation.} Enforcing this dependency-ordered execution over a larger reuse scope introduces a scalability limitation. Because bit-vectors are processed in an order different from their original positions, the architecture must route computed partial sums to dependent bit-vectors, retain them until reuse, and restore the resulting outputs to their original order. As the reuse scope and processing parallelism expand, the hardware cost of permutation networks and buffers grows approximately quadratically.

\subsubsection{Full-Pattern Storage-Based Reuse}

These methods reduce runtime computation by maintaining table entries for all possible bit-vector patterns and reusing their corresponding partial sums~\cite{LUTCore,BiQGEMM,UNPU,LUT-GEMM,mcbp}. As illustrated in Fig.~\ref{fig:methods}(b), partial sums are stored in pattern-associated entries and reused to avoid redundant accumulation. Realizing this comprehensive reuse requires table entries for every possible bit-vector pattern within the reuse scope.

\textit{Limitation.} Maintaining entries for all possible bit-vector patterns causes the required capacity to grow exponentially with the width of the reuse scope. This scaling remains even in LUT Tensor Core~\cite{LUTCore}, which exploits symmetry between bit patterns to halve the number of stored entries but leaves the asymptotic scaling exponential. Although MCBP~\cite{mcbp} exploits bit-pattern repetitiveness to merge redundant computations, it still requires entries for all possible group patterns rather than selectively retaining high-contribution ones. Moreover, MCBP relies on CAM-based matching to identify repeated patterns, introducing additional hardware overhead. Under practical hardware budgets, these designs must therefore narrow the reuse scope and process a given matrix region over multiple small rounds, reducing throughput and increasing partial-result handling.

\subsection{Motivation} \label{subsec:motivation}
\textbf{Reuse scope dilemma.}
The current PSR approaches thus face a dilemma: expanding the reuse scope improves execution efficiency but also rapidly increases hardware costs due to comprehensive reuse.
Crucially, this dilemma arises from treating all exposed patterns as equally necessary for reuse. 
Our profiling shows that the top 10\% of
patterns account for 36.86\% of the total contribution, indicating that
a compact subset captures a substantial share of the achievable
computation reduction.
This observation motivates \emph{selective reuse}: rather than narrowing the reuse scope, the design supports only those patterns within a large scope that contribute substantially to computation reduction. 

\textbf{Challenges of selective reuse.}
While selective reuse offers a promising way to overcome the reuse scope dilemma, it introduces new algorithmic and architectural challenges. 

At the algorithm level, the key challenge is to select a pattern set that fits within a limited pattern budget and maximizes computation reduction for each reuse scope. This requires identifying a beneficial subset based on the reuse opportunities within each scope, rather than indiscriminately enumerating all possible bit patterns.
Determining such a subset is not a simple matter of ranking patterns by how many additions each can eliminate, because different patterns may cover some of the same additions. 
Once one pattern is selected, another pattern
covering the same additions provides a smaller incremental benefit.
Selection becomes harder as wider reuse scopes expose
more candidate patterns.

At the architecture level, selective reuse raises two challenges. The first challenge is efficiently materializing the selected, input-dependent pattern sums. Although hot patterns can be determined offline, their partial sums depend on runtime inputs. Computing these sums off chip would require transferring them to the accelerator for each input, increasing off-chip memory traffic. This makes on-chip materialization preferable; however, simply materializing each pattern sum independently on chip would redundantly recompute intermediate sums shared across patterns, while reusing previously materialized sums without a predefined dependency order would require costly runtime scheduling hardware.


The second challenge is efficiently detecting runtime reuse. Identifying which selected patterns are contained in each bit-vector may require CAM-like associative matching and selection logic. Without lightweight support for both tasks, selective reuse would itself face scalability limitations as the pattern budget and processing parallelism increase.

\textbf{Design goals.}
To realize selective reuse without reintroducing the scalability limitations described above, the algorithm and architecture should satisfy the following design goals.

\emph{\uline{First, maximize computation reduction under a limited pattern budget.}}
Pattern selection must adapt to the reuse opportunities within
each reuse scope while accounting for overlap among candidates
rather than treating their contributions independently.
It should also support different pattern budgets to accommodate
varying hardware-resource constraints while keeping preprocessing
cost manageable for large reuse scopes.
\emph{\uline{Second, efficiently materialize input-dependent pattern sums on chip.}}
The design should avoid transferring precomputed sums for every input while minimizing redundant computation among pattern sums that share common terms. This requires organizing their construction so that intermediate results can be reused with little scheduling overhead.
\emph{\uline{Third, provide lightweight and scalable runtime reuse.}}
The architecture should identify and reuse the selected pattern sums without costly associative matching or complex selection logic. Its storage and control overheads should scale with the selected pattern budget, rather than with the full candidate-pattern space, while sustaining high processing parallelism.

Meeting these goals requires more than merely restricting the set of reused patterns in existing PSR architectures. In dependency-based reuse, even if dependency scheduling is performed offline, execution still relies on routing and buffering partial results and restoring outputs to their original order, leaving its scalability limitations largely unchanged~\cite{transarray}. In full-pattern storage-based reuse, the execution flow relies on entries covering the complete bit-pattern space~\cite{LUTCore,mcbp}. Simply reducing the number of entries does not provide the mechanisms needed to identify selected partial patterns within each bit-vector, materialize their sums, and process the remaining uncovered terms. Thus, existing PSR architectures cannot fully exploit the benefits of selective reuse through pattern restriction alone.

We address these limitations with HPE--HPPC, an algorithm--architecture co-design framework that integrates
pattern selection, pattern-sum construction, and runtime reuse
through a shared offline-generated representation.
HPE constructs a budgeted set of hot patterns and encodes
their dependency-ordered definitions and reuse locations.
HPPC directly consumes this representation to materialize
the selected pattern sums on chip, access them through direct
indexing, and process the remaining terms on a shared datapath.
The framework thus avoids global runtime dependency handling,
exhaustive pattern storage, and CAM-like associative matching,
enabling scalable selective reuse across varying hardware budgets.

\section{Proposal}
\subsection{Overall Framework} \label{subsec: overall arch and workflow}

\begin{figure}[t]
    \centering
    \hspace*{-5mm}\includegraphics[width=\linewidth]{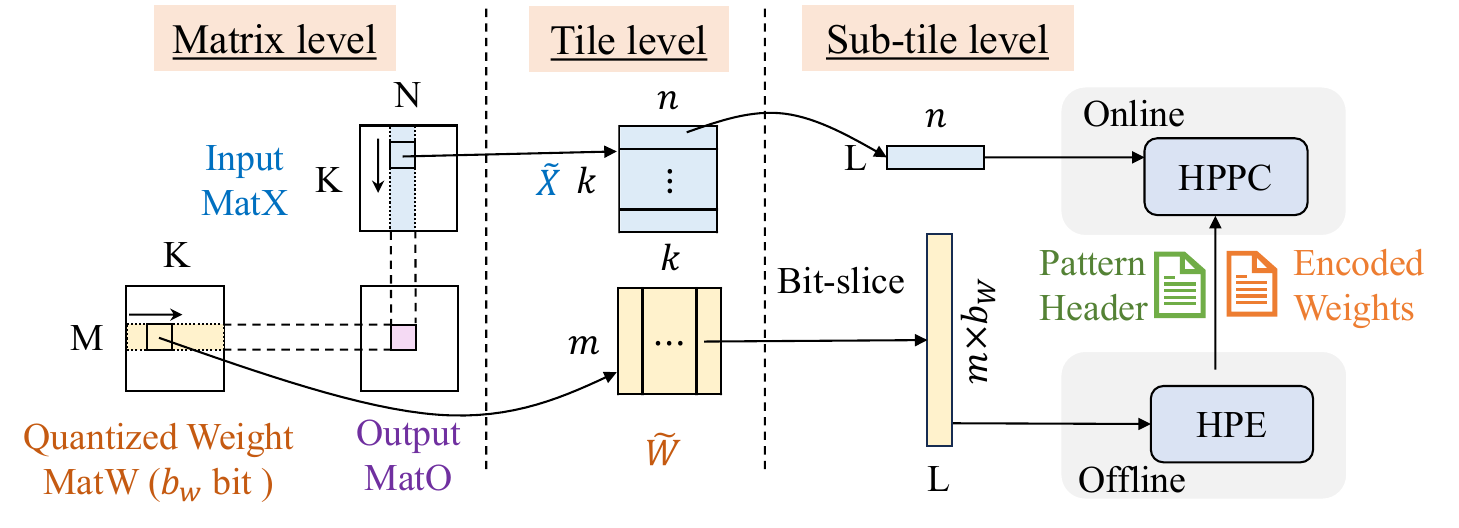}
    \caption{Overview of the HPE–HPPC framework, showing hierarchical reuse-scope decomposition, offline extraction and encoding, and online pattern-sum materialization and reuse.}
    \label{fig:overall_dataflow}
    \vspace{-3em}
\end{figure}

Figure~\ref{fig:overall_dataflow} shows the HPE--HPPC framework
for selective reuse in bit-sliced GEMM. Offline, HPE selects hot patterns under a configurable pattern budget and encodes their definitions and reuse locations. At runtime, HPPC materializes the corresponding partial sums from the input activations and caches them for reuse.

The framework operates on reuse scopes defined by hierarchical tiling. The $b_W$-bit quantized weight matrix $W \in \mathbb{Z}^{M \times K}$ and the input matrix $X \in \mathbb{Z}^{K \times N}$ stored in off-chip memory are first partitioned into tiles $\widetilde{W} \in \mathbb{Z}^{m \times k}$ and $\widetilde{X} \in \mathbb{Z}^{k \times n}$ sized to fit in the on-chip buffer. To expose parallelism in computing each output tile, $\widetilde{W}$ and $\widetilde{X}$ are further partitioned into sub-tiles of length $L$, with $\widetilde{W}$ partitioned column-wise and $\widetilde{X}$ row-wise. Each weight sub-tile is then decomposed into $b_W$ bit-planes, producing a binary weight sub-tile of size $(b_W \cdot m) \times L$ that defines one reuse scope processed within a single round.

HPE selects hot patterns for each reuse scope according to a configurable pattern budget $N_{\mathrm{pattern}}$ based on the desired hardware-resource usage (with one cache entry per retained pattern), and produces two preprocessed inputs.
These consist of a pattern header that specifies the dependency-consistent construction of the selected pattern sums, and encoded weights that represent each bit-vector using column and pattern indices. 
At runtime, they are supplied to HPPC together with the corresponding sub-tile of $\widetilde{X}$. Using the same lookup-and-accumulation datapath for both phases, HPPC first interprets the pattern header to materialize the selected pattern sums and then processes the encoded weights to reuse them.

\begin{figure*}[t]
    \centering
    \hspace*{-0mm}\includegraphics[width=1.0\linewidth]{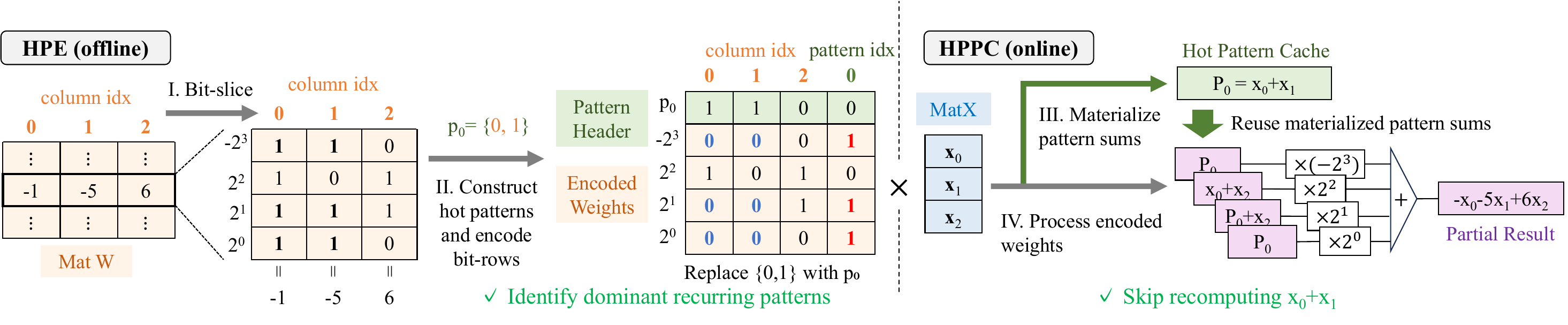}
    \vspace{-5mm}
    \caption{Example of the HPE–HPPC workflow, from offline hot-pattern extraction and weight encoding to online pattern-sum materialization and reuse.}
    \vspace{-2mm}
    \label{fig:overall_dataflow2}
\end{figure*}

Figure~\ref{fig:overall_dataflow2} illustrates selective reuse
within one reuse scope. Each hot pattern $p_i$ is defined by column indices, previously defined pattern indices, or both. Its corresponding sum $P_i$ is computed from the runtime input. In the example, HPE bit-slices the signed weight row $(-1,-5,6)$ and records $p_0=\{0,1\}$ in the pattern header. Three of the four encoded bit-rows reference $p_0$. The $2^1$ bit-row also retains column index~$2$.

At runtime, HPPC uses the header to compute $P_0=x_0+x_1$ once and stores it in the Hot Pattern Cache. From the most to the least significant bit, the encoded bit-rows yield $P_0$, $x_0+x_2$, $P_0+x_2$, and $P_0$. Accumulating these sums with bit weights $-2^3$, $2^2$, $2^1$, and $2^0$ gives the partial result $-x_0-5x_1+6x_2$.

 This workflow naturally applies to quasi-static weight matrices commonly assumed in DNN inference accelerators~\cite{da4ml, hardwired_asplos}. Section~\ref{subsec:hpe} describes how HPE selects hot patterns under a given budget and encodes the bit-rows. Section~\ref{subsec:hppc} explains how HPPC materializes and reuses the corresponding pattern sums on the shared datapath.

\subsection{HPE: Hot Pattern Encoding}
\label{subsec:hpe}

HPE is the offline preprocessing stage of the proposed framework
that transforms each bit-sliced weight sub-tile into a representation
that explicitly exposes partial-sum reuse.
Given a pattern-cache budget, HPE first identifies a set of hot patterns to minimize the total number of additions while preserving a dependency-consistent structure for efficient pattern-sum materialization.
It then generates a \emph{pattern header} and \emph{encoded weights}
based on the selected patterns for efficient execution by HPPC.

\subsubsection{Reuse Opportunities and Cache-Budgeted Objective}
\label{subsub: pattern_tendency}

For a bit-row, a pattern is any subset of at least two active terms,
rather than necessarily the entire bit-row.
Once the sum of these terms is materialized and cached, subsequent
occurrences can replace the corresponding additions with a single
indexed access.
A pattern's benefit therefore depends on both the additions it covers
and the number of times it can be reused.
We quantify this benefit by the \emph{contribution} of a pattern $p_i$:
{
\setlength{\abovedisplayskip}{3pt}
\setlength{\belowdisplayskip}{3pt}
\begin{equation}\label{eq1}
\mathrm{contrib}(p_i)
= \bigl(\mathrm{frequency}(p_i)-1\bigr)
  \times \mathrm{coverage}(p_i),
\end{equation}
}
where $\mathrm{frequency}(p_i)$ is the number of occurrences in the
current sub-tile representation and $\mathrm{coverage}(p_i)$ is the
number of additions replaced by one reference to $p_i$.
The subtraction of one accounts for the additions required to
materialize the pattern sum once.

HPE seeks to minimize the total number of additions under
a given pattern budget:
\begin{equation} \label{eq:minimize}
A_{\mathrm{header}}(\mathcal{P})
+ A_{\mathrm{weight}}(\mathcal{E}),
\qquad |\mathcal{P}|\le N_{\mathrm{pattern}},
\end{equation}
where $\mathcal{P}$ denotes the retained pattern dictionary and
$\mathcal{E}$ the corresponding bit-row expressions.
$A_{\mathrm{header}}$ and $A_{\mathrm{weight}}$ denote the
additions required for pattern-sum materialization and
encoded-weight processing, respectively.

However, identifying the optimal pattern set is nontrivial.
For a sub-tile of width $L$, there are $2^L-1-L$ possible
nontrivial column patterns, yielding
$\binom{2^L-1-L}{N_{\mathrm{pattern}}}$ possible pattern sets
of size $N_{\mathrm{pattern}}$ even before considering
dependencies among patterns.
This optimization is closely related to ensemble computation,
an NP-hard problem that seeks to minimize the number of
operations by sharing common intermediate results
\cite{ensemble,additive_circuit}.

A straightforward heuristic is therefore to rank patterns
by their initial contributions and retain those with the highest scores under a given pattern budget.
Even with only a few retained patterns, this one-shot ranking
eliminates many of the additions left after zero-bit skipping
(Fig.~\ref{fig:rule_VS_n_add}).

However, there is room to reduce the number of additions further
by accounting for overlap among patterns, which this one-shot
ranking overlooks.
For example, if $P_1=x_1+x_2$ and $P_2=x_1+x_3$ both have high
initial contributions, adopting $P_1$ can reduce the opportunities
to reuse $P_2$, since part of their reuse opportunities has already
been captured by $P_1$.
Therefore, the contributions of the remaining candidates should
be dynamically updated as patterns are adopted.

Another consideration is the cost of materializing the selected
pattern sums.
For example, if $P_1=x_1+x_2$ and $P_2=x_1+x_2+x_3$ are both
retained, materializing $P_2$ as $P_1+x_3$ avoids recomputing
$x_1+x_2$.
Thus, the overall benefit of a pattern set depends not only on
which patterns are retained but also on how their sums are constructed.
Organizing these dependencies offline further enables efficient
materialization without runtime dependency scheduling.

Based on these observations, HPE jointly considers pattern
selection with dynamically updated contributions and
dependency-aware pattern construction.

\subsubsection{Cache-Budgeted Pattern Construction}
\label{subsub: algo_explanation}

Guided by the observations in Sec.~\ref{subsub: pattern_tendency},
HPE iteratively constructs hot patterns whose sums fit in the
available pattern cache. At each iteration, HPE selects the pair
with the highest current contribution, replaces its occurrences
in the affected bit-rows with a new pattern index, and updates
candidate contributions to account for overlap. Each new pattern
refers only to columns or previously constructed patterns, so the
construction order gives HPPC a topological order for materializing
the pattern sums.

\begin{figure*}[t]
    \centering
    \hspace*{-2mm}\includegraphics[width=\linewidth]{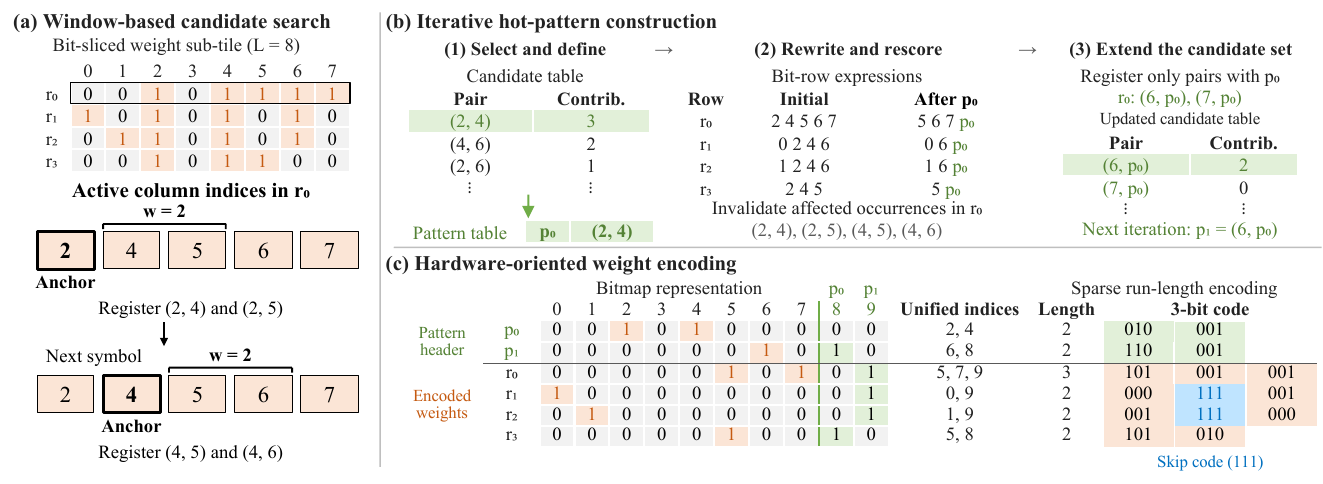}
    \vspace{-0em}
    \caption{HPE example showing (a) window-based candidate search, (b) iterative hot-pattern construction, and (c) sparse run-length encoding.}
    \vspace{-2mm}
    \label{fig:algorithm}
\end{figure*}

Building on this iterative pair-substitution step, which is similar
to one used in top-down common-subexpression elimination
(TD-CSE)~\cite{td_cse}, HPE explicitly controls both how many
patterns it retains and which candidate pairs it registers.
A configurable pattern budget limits the number of retained
patterns, allowing designers to trade off addition reduction
against on-chip storage. A configurable search window limits
pair registration within each bit-row while HPE aggregates
contributions across the entire reuse scope (Fig. \ref{fig:algorithm}(a)). This reduces
preprocessing time when exploring different reuse-scope widths
and pattern budgets.



Figure~\ref{fig:algorithm}(b) illustrates the construction procedure.
HPE maintains two tables: the Candidate table, which records
candidate pairs and the rows in which they are registered,
and the Pattern table, which records adopted pattern definitions.
Initially, HPE scans the active column indices of each bit-row
to enumerate candidate pairs $(u,v)$, where $u$ and $v$
are referred to as symbols.
A bit-row containing $s$ active symbols exposes
$\binom{s}{2}$ possible pairs.
Instead of registering all these pairs, HPE orders the symbols
by column index and pairs each symbol with at most the next
$w$ symbols, where $w$ denotes the search window size.
This limits the number of initially registered occurrences
per bit-row to at most $sw$.
When scoring a candidate pair, we count only its currently
registered occurrences across the rows of the sub-tile.

HPE then repeats the following steps:

\begin{enumerate}[topsep=0pt, partopsep=0pt]
    \item \textbf{Select and define.}
    HPE selects the pair with the highest current contribution,
    defines a new pattern $p_i=(u,v)$, and assigns its index
    in creation order.

    \item \textbf{Rewrite and rescore.}
    In each bit-row where the selected pair is registered,
    HPE removes its constituent symbols and appends the new
    symbol $p_i$ to the end of the list.
    All registered occurrences involving the removed symbols
    in these rows are invalidated, and the contributions of
    the affected candidates are updated accordingly.

    \item \textbf{Extend the candidate set.}
    HPE treats $p_i$ as an ordinary symbol to explore larger
    patterns.
    Rather than pairing $p_i$ with all remaining symbols,
    HPE registers only pairs between $p_i$ and up to $w$
    preceding symbols in each updated bit-row.
    Thus, at most $w$ new occurrence records are added per
    rewritten row.
    Pairs between existing symbols are not newly registered
    even if they fall within the window after substitution.
\end{enumerate}

Once the pattern budget is reached, HPE checks for patterns
whose sole reference occurs in another pattern definition.
Such patterns are inlined into their respective parent patterns
and removed from the dictionary.
If inlining frees cache entries, HPE resumes pattern construction.
This process repeats until the pattern budget is reached
with no further inlining possible or no candidate with a
positive contribution remains.
Consequently, retained patterns may directly contain more
than two symbols.

The search window limits candidate registration without
narrowing the reuse scope, since pattern contributions are
aggregated across the entire sub-tile.
In our experiment, this provides a favorable trade-off between preprocessing
cost and addition reduction, as shown in
Sec.~\ref{subsub:hpe algorithm evaluation}.

\subsubsection{Hardware-Oriented Weight Encoding}
\label{subsub:sparse run-length}

HPE uses \emph{sparse run-length encoding} to store the bitmap produced
by hot-pattern construction in a compact format that HPPC can process.
Each retained pattern adds a header row for its definition and a column
through which other rows can reference it, expanding the bitmap in both
dimensions. Wherever the pattern is used, a single set bit in its
reference column replaces the set bits for its constituent operands.
HPE can exploit the resulting sparsity because HPPC needs only the
boundaries of the bit-rows and the positions of the set bits within
each row.

The encoded format represents each bit-row using two fields:
\emph{Length} to delimit the row and \emph{Code} to encode
the sequence of gaps identifying its set-bit positions.
Since HPPC processes operand references in row order,
the number of set bits in a row tells HPPC how many
references to consume before advancing to the next row.
HPE records this count in \emph{Length}.
Storing each set-bit position as an absolute column index
would require enough bits per reference to address the
full width of the bitmap.
HPE reduces the code width by encoding the gap to each
successive set bit.

HPE represents long gaps with short, fixed-width codes by reserving the
largest code value as a \emph{skip code}. The first gap counts the zeros
before the first set bit, starting at column zero. Each subsequent gap
counts the zeros between consecutive set bits. For a code width of
$b_{\mathrm{code}}$ bits, the skip code $S = 2^{b_{\mathrm{code}}}-1$
advances the column position by $S$ without emitting an operand
reference. HPE encodes each gap as zero or more skip codes followed by
one code for the remaining gap, which ranges from $0$ to $S-1$.

In Fig.~\ref{fig:algorithm}(c), bit-row $r_1$ has set bits at unified indices~0
and~9. Its \emph{Code} field contains three 3-bit codes,
\texttt{000 111 001}. The first code, \texttt{000}, selects
index~0. The skip code \texttt{111} advances past indices~1
through~7 without emitting an operand reference. The final code,
\texttt{001}, skips index~8 and selects index~9. The first and
last codes each emit one operand reference, giving $r_1$ a
\emph{Length} of~2.

The pattern header and the encoded weights share this format,
allowing HPPC to use the same decoding and lookup datapath for
both. For a sub-tile with $L$ original columns, an index $c<L$
selects row vector $x_c$ of MatX, and index $L+i$ selects the
cached sum $P_i$ for pattern $p_i$. In Fig.~\ref{fig:algorithm}(c), $L=8$.
The header row for $p_0$ references indices~2 and~4, so HPPC
computes $P_0=x_2+x_4$ and stores it at index~8. The next
header row references indices~6 and~8, so HPPC computes
$P_1=x_6+P_0$ and stores it at index~9. When HPPC then
processes bit-row $r_1$, its two references fetch $x_0$ and
the cached sum $P_1$.

On Gemma4 E2B, 4-bit gap codes reduce position storage from 6 bits to
an average of 4.65 bits per operand reference, including skip codes.
In this configuration ($w=8$, $L=16$, and $N_{\mathrm{pattern}}=32$),
an absolute index requires 6 bits to address all 48 columns. At a
sequence length of 2,048 and a batch size of one, the encoded format
reduces the inference memory footprint by 27.5\% relative to the
bitmap representation.

\subsection{HPPC: Hot Pattern Precompute Caching} \label{subsec:hppc}

\begin{figure}[t]
    \centering
    \includegraphics[width=1.0\linewidth]{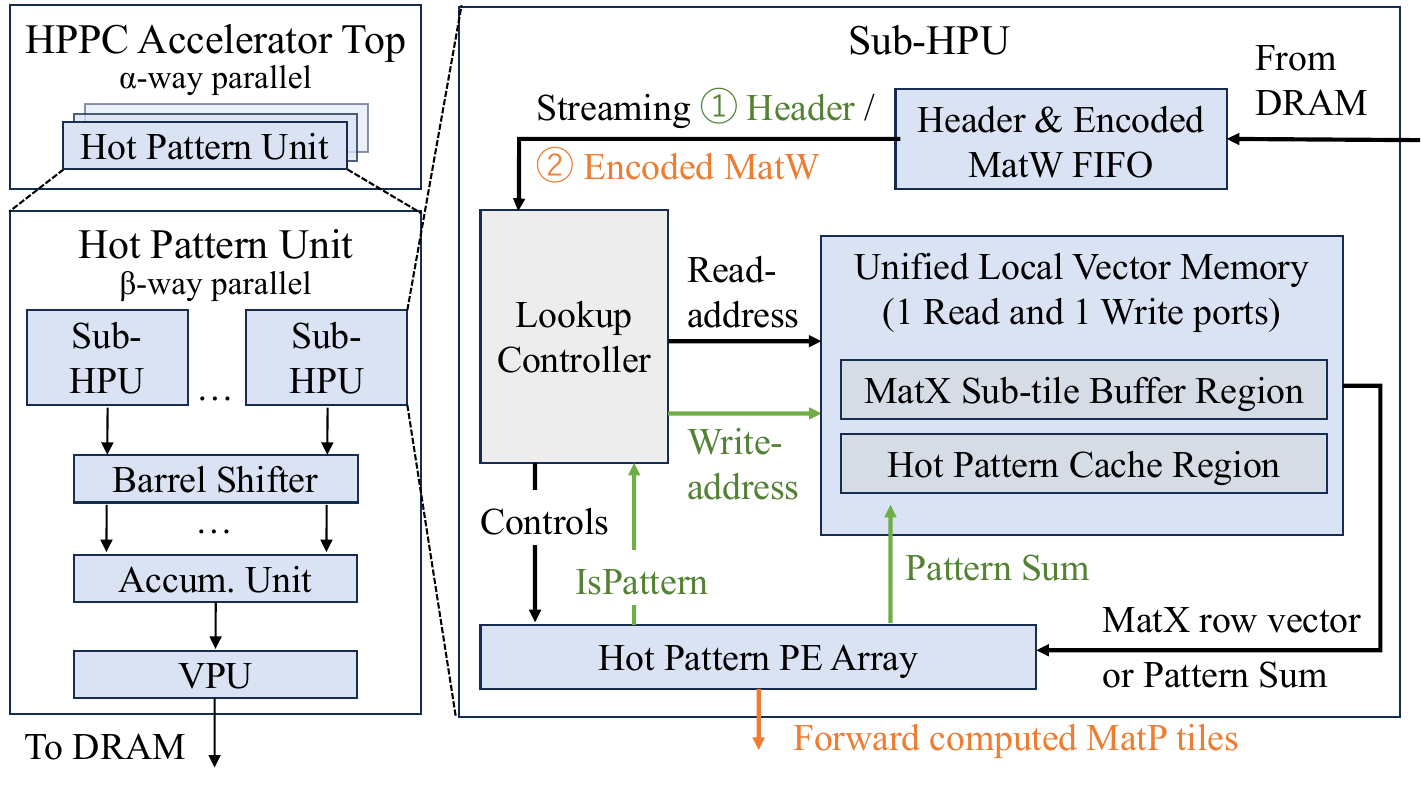}
    \vspace{-6mm}
    \caption{HPPC architecture with parallel Sub-HPUs sharing the pattern-sum materialization and encoded-weight processing datapath.}
    \label{fig:overall_architecture}
    \vspace{-4mm}
\end{figure}

\begin{figure*}[t]
    \centering
    \includegraphics[width=1.0\linewidth]{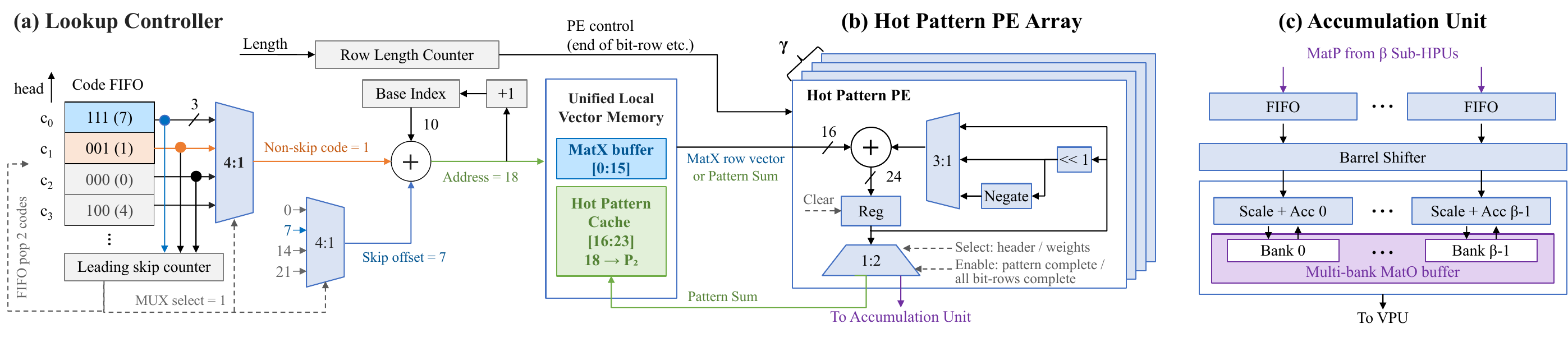}
    \vspace{-1em}
    \caption{Microarchitecture of HPPC.
(a) Lookup Controller with parallel sparse run-length
decoding and direct indexing.
(b) Hot Pattern PE Array shared between pattern-sum
materialization and encoded-weight processing.
(c) Barrel-shifter-based accumulation path for
conflict-free writes to the multi-bank MatO buffer.}
    \label{fig:hppc_uarch}
    \vspace{-2mm}
\end{figure*}

HPPC realizes the architectural side of selective reuse by
materializing and caching only the pattern sums selected by
HPE and reusing them through direct-index lookups on the same
datapath.
Figure~6 illustrates the runtime architecture.
Following the matrix-level partitioning into tiles, the
top-level HPPC accelerator instantiates $\alpha$ Hot Pattern
Units (HPUs), each responsible for producing a distinct output
tile of $O$.
Within each HPU, $\beta$ Sub-HPUs process the corresponding
MatW and MatX sub-tiles in parallel through bit-sliced
computation, and their partial results are accumulated into
the output tile.

To support this sub-tile processing, each Sub-HPU contains
a Header and Encoded MatW FIFO for streaming HPE-generated
pattern headers and encoded weights, a Lookup Controller,
a Unified Local Vector Memory that integrates both the MatX
Sub-tile Buffer Region and the Hot Pattern Cache Region,
and a Hot Pattern PE Array composed of $\gamma$ parallel PEs,
which performs both materialization and reuse.
During runtime, the Lookup Controller reconstructs unified
indices from the sparse run-length codes to directly access
the corresponding MatX row vectors or cached pattern sums.
Using this shared datapath, each Sub-HPU first processes
the \textbf{pattern header} (\textcircled{1}) to materialize
reusable pattern sums, which are written into the Hot Pattern
Cache Region via the PE Array.
It then processes the \textbf{encoded MatW stream}
(\textcircled{2}), reusing the cached pattern sums to skip
redundant additions.

Once the PE Array generates a partial-result row (MatP),
it is forwarded through a lightweight barrel shifter shared
across the $\beta$ Sub-HPUs to remap row positions and avoid
write-bank conflicts.
The vectors are then accumulated in the Accumulation Unit
to form the MatO tile.
This streaming design avoids large intermediate buffers
and requires no global reorder network.
By tightly integrating HPE with HPPC, the architecture
leverages the pattern locality exposed by the tiling hierarchy
to achieve substantial addition reduction under a constrained
on-chip memory budget.

The following subsections detail three tightly coupled
aspects of HPPC's microarchitecture:
(1) \emph{Direct-Index Lookup}, which reconstructs unified
indices for direct operand access;
(2) \emph{Header-Driven Pattern Sum Materialization}, which
materializes reusable pattern sums in the on-chip cache;
and (3) \emph{Encoded Weight Processing and Accumulation},
which reuses cached pattern sums during encoded-weight
execution and forwards completed MatP rows to the downstream
accumulation pipeline.

\subsubsection{Direct-Index Lookup}

The Lookup Controller reconstructs unified indices from
the sparse run-length codes generated by HPE and uses them
as read addresses to the Unified Local Vector Memory.
Since a single operand reference may involve multiple
skip codes, processing these codes sequentially would
introduce additional cycles for operand lookup.
To avoid this overhead, HPPC decodes multiple consecutive
codes in parallel, as shown in Fig.~7(a).

The Lookup Controller examines the first four codes
($c_0,c_1,c_2,c_3$) in the Code FIFO and counts the
consecutive skip codes from its head.
This count controls two multiplexers: one selects the
first non-skip code, while the other selects the
corresponding offset from $0$, $S$, $2S$, and $3S$,
where $S$ is the number of indices skipped by each
skip code.
The selected values are added to a base index to obtain
the next read address.
The base index is initialized to zero at the beginning
of each row and updated to the decoded index plus one
after each accepted read request.

Figure~\ref{fig:hppc_uarch}(a) shows the lookup following a read of index~9,
with the base index set to~10. At the head of the Code FIFO,
$c_0$ is the skip code \texttt{111} and $c_1$ is the non-skip
code \texttt{001}. The leading skip count is one, so the two
multiplexers select the value of $c_1$ (1) and the skip offset
$S=7$. Adding these values to the base index gives the read
address $10+1+7=18$. With $L=16$, this address equals $L+2$
and selects the cached pattern sum $P_2$. The four-code
lookahead handles gaps of up to $4S-1$, covering the maximum
gap $L+N_{\mathrm{pattern}}-1$ for both the 8-entry cache
with 3-bit codes and the 32-entry cache with 4-bit codes.

At the start of each bit-row, the Lookup Controller loads the
reconstructed \emph{Length} value into the Row Length Counter.
Each accepted operand read decrements the counter by one and
advances the Code FIFO past the first non-skip code. In
Fig.~7(a), the controller therefore pops two codes, $c_0$ and
$c_1$, for the single read of $P_2$. When the counter reaches
zero, the controller signals the end of the bit-row to the
Hot Pattern PE Array. When the required codes, row length,
and memory read port are available, HPPC can issue one operand
read per cycle. Each decoded index directly addresses the
requested operand, eliminating the need for runtime associative
pattern matching or CAM-like hardware.

\subsubsection{Header-Driven Pattern Sum Materialization}

Before processing the encoded weights, HPPC first materializes
pattern sums by fetching the vectors specified by the decoded
unified indices from the Unified Local Vector Memory and
accumulating them in the Hot Pattern PE Array, as shown in
Fig.~7(b).
During header processing, each completed pattern sum is written
into the Hot Pattern Cache rather than forwarded to the
downstream accumulation pipeline.

The Lookup Controller tracks the number of completed pattern
definitions using a lightweight counter.
When all operands of a pattern definition have been accumulated,
the resulting pattern sum $P_i$ is written to address $L+i$,
where $i$ is the number of previously materialized pattern sums.
The accumulator is then cleared for the next pattern definition.
Once the counter reaches the number of retained patterns
specified for the sub-tile, the controller switches to
encoded-weight processing.

During materialization, a newly generated pattern sum may
itself reuse one or more previously materialized pattern sums
as input operands.
Since HPE arranges the pattern definitions in topological order,
every referenced pattern sum has already been materialized
when needed.
This hardware-friendly dependency structure allows HPPC to
materialize the selected pattern sums in a single forward pass
without runtime dependency resolution or dedicated scheduling
hardware.

\subsubsection{Encoded Weight Processing and Accumulation}
\label{subsub:encoded weight and accum}
After the header-driven materialization phase, each Sub-HPU
starts processing the encoded weights using the same decoding
and lookup datapath.
When a reconstructed unified index refers to a retained
pattern, HPPC replaces the repeated accumulation of its
constituent vectors with a single cache lookup, thereby
skipping redundant additions.

As shown in Fig.~7(b), the same Hot Pattern PE datapath
used in the header phase is reused during encoded-weight
execution.
For each bit-row, the PE accumulates the fetched vectors
to form its partial sum.
Unlike header processing, the PE processes the $b_W$
bit-rows of each weight row from MSB to LSB,
performing a left shift at each bit-row boundary.
For two's-complement signed weights, the shifted register
value is negated when transitioning from the MSB to
the next bit-row.
The partial sums are held in 24-bit signed registers to
prevent overflow in the evaluated configurations.
Once all bit-rows of the original weight row have been
processed, the resulting MatP vector represents the integer
contribution of an $L$-column slice to one output row.

The generated MatP vectors are then sent to the shared
barrel shifter, as shown in Fig.~\ref{fig:hppc_uarch}(c).
The weight-row processing order is cyclically offset
across Sub-HPUs so that concurrent MatP vectors target
distinct banks of the multi-bank MatO buffer.
At each rotation, the barrel shifter routes these vectors
to their destination banks, enabling parallel accumulation
without write conflicts.
Contributions from different $K$-dimension slices to
the same output row are accumulated over successive
rotations.

To support group-wise weight quantization, each
$L$-column slice is aligned within a quantization group.
For example, with $k=256$, $L=16$, and a group size of 32,
each weight-tile row spans eight quantization groups,
each containing two slices.
Before updating MatO, HPPC applies the corresponding
row- and group-specific weight scale to each MatP vector
using fixed-point arithmetic.
The rescaled contributions share a common fixed-point
format, allowing the Accumulation Unit to combine results
from different quantization groups through integer addition.

The number of additions can vary across the $\beta$
Sub-HPUs, potentially introducing synchronization stalls
at each rotation.
However, FIFOs placed before the barrel shifter absorb
these timing differences, allowing the Sub-HPUs to
continue processing.
Any MatP vectors still buffered when the current sub-tiles
finish processing can be accumulated during the loading
and header materialization of subsequent sub-tiles.
This design mitigates synchronization overhead while
preserving conflict-free accumulation and avoiding the
heavy output-routing logic required in prior approaches.

HPPC employs a vector processing unit (VPU) for
post-processing, including output dequantization and
activation zero-point correction, similar to prior
accelerators~\cite{transarray}.
\section{Evaluation}

\subsection{Evaluation Setup}

The evaluation is conducted on an AMD Alveo U50 accelerator equipped with HBM2 memory providing a peak bandwidth of 316 GB/s~\cite{amd_u50}.
All modules of the proposed HPPC architecture are implemented in Verilog and synthesized using Vivado 2022.2 ~\cite{amd_vivado_2022_2}. 
For performance evaluation, we use an in-house cycle-accurate simulator that directly operates on the Verilog-level design behavior. Hardware resource usage (LUTs, FFs, and BRAMs) and estimated power are obtained from post-synthesis utilization reports. 

We compare the proposed architecture against a bit-level sparsity baseline and two prior Partial-Sum Reuse accelerators, Transitive Array ~\cite{transarray} and LUT Tensor Core ~\cite{LUTCore}. The bit-level sparsity baseline is derived from the same HPPC execution datapath, but excludes the Hot Pattern Cache and the associated pattern-reuse flow, exploiting only conventional zero-skipping without partial-sum
reuse. 
We implemented ~\cite{transarray} and ~\cite{LUTCore} in synthesizable RTL. To validate these implementations, we confirmed consistency with the reported buffer capacities, module-level resource breakdowns, and hardware-scaling trends.

Scaling factors and resource configurations are conservatively chosen, and all compared architectures are evaluated using the same simulation methodology. 
To focus on architectural differences rather than implementation-dependent frequency variations, we used a common 200 MHz setting, supported by positive post-route internal setup slacks of $+0.397$, $+0.072$, and $+0.967$ ns for HPPC-Plus,~\cite{transarray}, and~\cite{LUTCore}, respectively.


For the algorithm-level evaluation, we use random synthetic
binary matrices generated using 100 different seeds to stress-test pattern diversity,
as well as all FFN and
attention-projection weight matrices from Gemma-3-4b-it-HQQ-INT8-INT4
~\cite{gemma3,gemma3_int8int4,wolf-etal-2020-transformers}
and Qwen3-4B-INT8-INT4
~\cite{qwen3,qwen3_int8int4,wolf-etal-2020-transformers},
representing realistic workloads.
For the performance evaluation, we additionally include
Gemma4 E2B~\cite{gemma4-e2b}, which employs mixed INT2/INT4
precision for its projection and FFN weights.
Unless otherwise specified, the HPE search window size is
set to $w=2$.
Our method preserves the exact integer arithmetic of
bit-sliced GEMM without introducing additional approximation.

\begin{figure*}[t]
    \centering
    \includegraphics[width=1.0\linewidth]{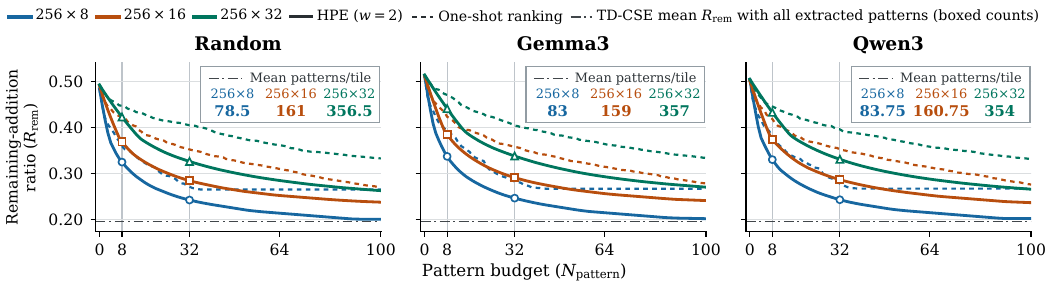}
    \vspace{-2em}
    \caption{Trade-off between \# of retained hot patterns and remaining-addition ratio for Random, Gemma3 and Qwen3.}
    \label{fig:rule_VS_n_add}
\end{figure*}

\subsection{HPE Algorithm Evaluation} \label{subsub:hpe algorithm evaluation}

\subsubsection{Selection Quality and Generality}

We study how the pattern budget ($N_{\mathrm{pattern}}$)
affects the remaining-addition ratio ($R_{\mathrm{rem}}$)
under different weight sub-tile shapes, characterized by
the number of bit-rows ($b_W \cdot m$) and the reuse-scope
width ($L$).
Taking into account the materialization overhead of pattern
sums, $R_{\mathrm{rem}}$ is defined as
\begin{equation} \label{eq:Rrem}
    R_{\mathrm{rem}} =
    \frac{A_{\mathrm{header}} + A_{\mathrm{weight}}}
    {(b_W \cdot m) \cdot L},
\end{equation}
where $A_{\mathrm{header}}$ and $A_{\mathrm{weight}}$
denote the number of additions required for pattern-sum
materialization and encoded-weight processing, respectively.

Figure~\ref{fig:rule_VS_n_add} compares HPE with the one-shot
contribution-ranking approach discussed in Sec.~\ref{subsub: pattern_tendency}
and TD-CSE run to completion without a pattern budget constraint.
The horizontal dash-dotted lines indicate the mean
$R_{\mathrm{rem}}$ achieved by TD-CSE, which is approximately
0.2 across all evaluated sub-tile shapes and benchmarks.
The corresponding mean pattern counts are shown in the boxes.
Overall, $R_{\mathrm{rem}}$ decreases as $N_{\mathrm{pattern}}$
increases, demonstrating that the extent of computation
reduction can be tuned through the pattern budget.
Under the same budget, smaller reuse-scope widths generally
provide greater addition reduction because recurring patterns
are concentrated within a smaller pattern space.

Compared with the one-shot approach, HPE achieves greater
addition reduction under the same pattern budget.
For example, for Gemma3 sub-tiles of shape $(256,16)$,
HPE reduces $R_{\mathrm{rem}}$ to approximately 0.29
with only 32 patterns, whereas the one-shot approach
leaves approximately 0.35.
This advantage can be understood from Eqs. ~\ref{eq:minimize} and ~\ref{eq:Rrem}.
For a given sub-tile shape, minimizing $R_{\mathrm{rem}}$
is equivalent to minimizing $A_{\mathrm{header}}+A_{\mathrm{weight}}$,
the objective defined in Sec.~~\ref{subsub: pattern_tendency}.
The contribution score in Eq. 1 reflects the immediate
net addition reduction from adopting a candidate under
the current representation.
By dynamically updating this score after each substitution,
HPE greedily reduces the objective while accounting for
pattern overlap.
Furthermore, constructing larger patterns from
previously adopted ones reduces $A_{\mathrm{header}}$
by reusing intermediate pattern sums.
For Qwen3 at $N_{\mathrm{pattern}}=32$, this dependency-aware
materialization reduces $A_{\mathrm{header}}$ by 54.8\%
and total additions by 9.6\% compared with independently
materializing the same patterns from their original columns.

More importantly, HPE recovers a substantial fraction
of the addition reduction achieved by TD-CSE while
retaining considerably fewer patterns.
For Qwen3 sub-tiles of shape $(256,16)$,
TD-CSE extracts 160.75 patterns on average, whereas
HPE captures approximately 70\% of its addition
reduction beyond bit-level sparsity with only
one-fifth as many patterns ($N_{\mathrm{pattern}}=32$).
These results demonstrate the effectiveness of selective
reuse under limited cache capacities across diverse
workloads.

While wider reuse scopes exhibit slightly greater variation,
the coefficient of variation of $R_{\mathrm{rem}}$
(standard deviation divided by the mean) remains around
0.05 for $(256,16)$ sub-tiles across all benchmarks
and pattern budgets.
This consistency helps balance workloads across parallel
Sub-HPUs and minimize synchronization overhead.

\subsubsection{Preprocessing Scalability and Cache Efficiency}

\begin{figure}[t]
    \centering
    \includegraphics[width=1.0\linewidth]{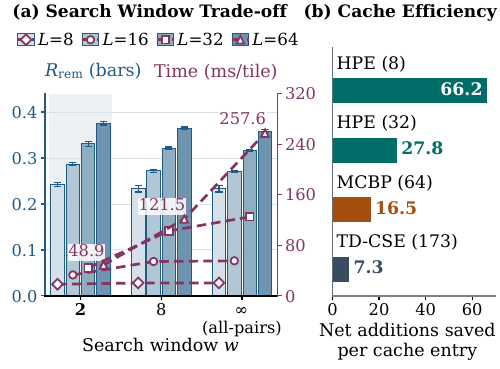}
    \vspace{-2em}
    \caption{Preprocessing scalability and cache efficiency of HPE:
(a) trade-off between addition reduction and extraction time;
(b) comparison of net additions saved per cache entry.}
    \vspace{-2mm}
    \label{fig:hpe_tradeoff}
\end{figure}

We evaluate the preprocessing scalability and cache
efficiency of HPE using sub-tiles sampled from Qwen3.
Figure~\ref{fig:hpe_tradeoff}(a) shows the impact of
the search window size $w$ across different reuse-scope
widths with $N_{\mathrm{pattern}}=32$, where
$w=\infty$ corresponds to all-pairs search.
In terms of addition reduction, even with a search
window as small as $w=2$, the increase in
$R_{\mathrm{rem}}$ relative to all-pairs search remains
within approximately two percentage points across
all evaluated widths.
This indicates that most of the reuse benefits can be
preserved without exhaustive pair registration.

In terms of extraction time, the benefit of window-based
search becomes increasingly pronounced as $L$ increases.
For $L=64$, reducing $w$ from $\infty$ to 2 decreases
the extraction time from 257.6 to 48.9 ms per sub-tile,
an 81.0\% reduction.
This improvement stems from limiting candidate registration
during initialization and registering at most $w$ new
occurrences per rewritten row during pattern construction.
At the model level, on an AMD EPYC 7702 CPU,
HPE preprocesses all FFN and attention-projection weights
of Qwen3 in 21 min using 100 parallel threads, with a peak
memory usage of 4.19 GiB
($L=16$, $N_{\mathrm{pattern}}=32$, $w=2$).
Given the substantial reduction in preprocessing cost
with only a marginal increase in $R_{\mathrm{rem}}$,
we adopt $w=2$ as the default setting.

Figure~\ref{fig:hpe_tradeoff}(b) compares the cache efficiency
of HPE, MCBP, and TD-CSE, all of which exploit bit-pattern
repetitiveness.
We evaluate these methods using $(256,16)$ sub-tiles
and measure the net additions saved per cache entry
by subtracting the total addition count with reuse from
that with bit-level sparsity alone and dividing the
difference by the allocated number of cache entries.
For MCBP, we transpose each sub-tile to accommodate
the $(4,256)$ group shape adopted in the original
work~\cite{mcbp}, resulting in four groups with a total
of $4 \times 2^4 = 64$ entries.
For TD-CSE, we allocate 173 entries, corresponding to
the maximum dictionary size obtained across the sampled
sub-tiles when run to completion.

With pattern budgets of 8 and 32, HPE saves 66.2 and
27.8 additions per cache entry, respectively, outperforming
MCBP (16.5) and TD-CSE (7.3).
Unlike HPE, MCBP allocates entries for all possible group
patterns, while TD-CSE continues extracting patterns
with diminishing contributions.
Although imposing a pattern budget on TD-CSE could
improve its cache efficiency, the high preprocessing cost
of all-pairs search remains, particularly for wider reuse
scopes, as shown in Fig.~\ref{fig:hpe_tradeoff}(a).

Overall, HPE enables efficient hot-pattern selection
under limited cache capacities and facilitates hardware
design-space exploration through reduced preprocessing time.

\subsection{HPPC Architecture Evaluation}

\subsubsection{Hardware Cost and Design-Space Exploration}

\begin{table}[t]
    \centering
    \caption{Resource and power comparison on Alveo U50.}
    \label{table:resource_power}
    \vspace{-1mm}
    \renewcommand{\arraystretch}{1.08}
    \resizebox{\columnwidth}{!}{%
    \begin{tabular}{@{}lrrrr@{}}
        \toprule
        Configuration
        & LUT
        & FF
        & BRAM Capacity
        & Total Power \\
        \midrule

        Available
        & 872K
        & 1{,}743K
        & 6{,}048 KB
        & -- \\

        Baseline
        & 217{,}260
        & 591{,}216
        & 221 KB
        & 30.73 W \\

        Transitive Array~\cite{transarray}
        & 444{,}015
        & 609{,}242
        & 480.0 KB
        & 34.30 W \\

        LUT Tensor Core~\cite{LUTCore}
        & 218{,}796
        & 591{,}216
        & 367.5 KB
        & 30.92 W \\

        HPPC-Lite (Ours)
        & 242{,}988
        & 603{,}600
        & 313.5 KB
        & 31.50 W \\

        HPPC-Plus (Ours)
        & 246{,}924
        & 605{,}040
        & 475.5 KB
        & 31.73 W \\

        \bottomrule
    \end{tabular}%
    }
    \vspace{-4mm}
\end{table}

We implement HPPC for $b_W=4$-bit weights and
$b_X=8$-bit activations.
Following the weight-tile height adopted in
Transitive Array~\cite{transarray}, we set $m=64$
and use a tile shape of $(m,k,n)=(64,256,48)$,
with $\alpha=6$, $\beta=16$, and $\gamma=48$.
Given the greater addition reduction at smaller $L$
observed in Fig.~\ref{fig:rule_VS_n_add},
we adopt $L=k/\beta=16$, the smallest reuse-scope
width that allows an entire tile to be processed
in a single round.
Based on the cache efficiency shown in
Fig.~\ref{fig:hpe_tradeoff}(b), we select two
representative pattern budgets of
$N_{\mathrm{pattern}}=8$ and $32$, referred to as
HPPC-Lite and HPPC-Plus, respectively.
The former prioritizes cache efficiency, while the latter
achieves greater addition reduction with a larger cache.

Table~\ref{table:resource_power} summarizes the hardware resource
usage and power consumption of all designs. Both HPPC
configurations use LUT resources comparable to those of the
baseline and LUT Tensor Core, while requiring substantially fewer
LUTs than Transitive Array. In terms of BRAM capacity, HPPC-Lite
uses 313.5~KB, which is comparable to the 367.5~KB required by
LUT Tensor Core. HPPC-Plus allocates a larger pattern cache and
uses 475.5~KB, comparable to the 480.0~KB required by Transitive
Array~\cite{transarray}. Despite the additional pattern-cache support, both HPPC
configurations incur only a 2.5--3.3\% power overhead over
the baseline and consume 7.5--8.2\% less power than
Transitive Array.

\begin{figure}[t]
    \centering
    \includegraphics[width=1.0\linewidth]{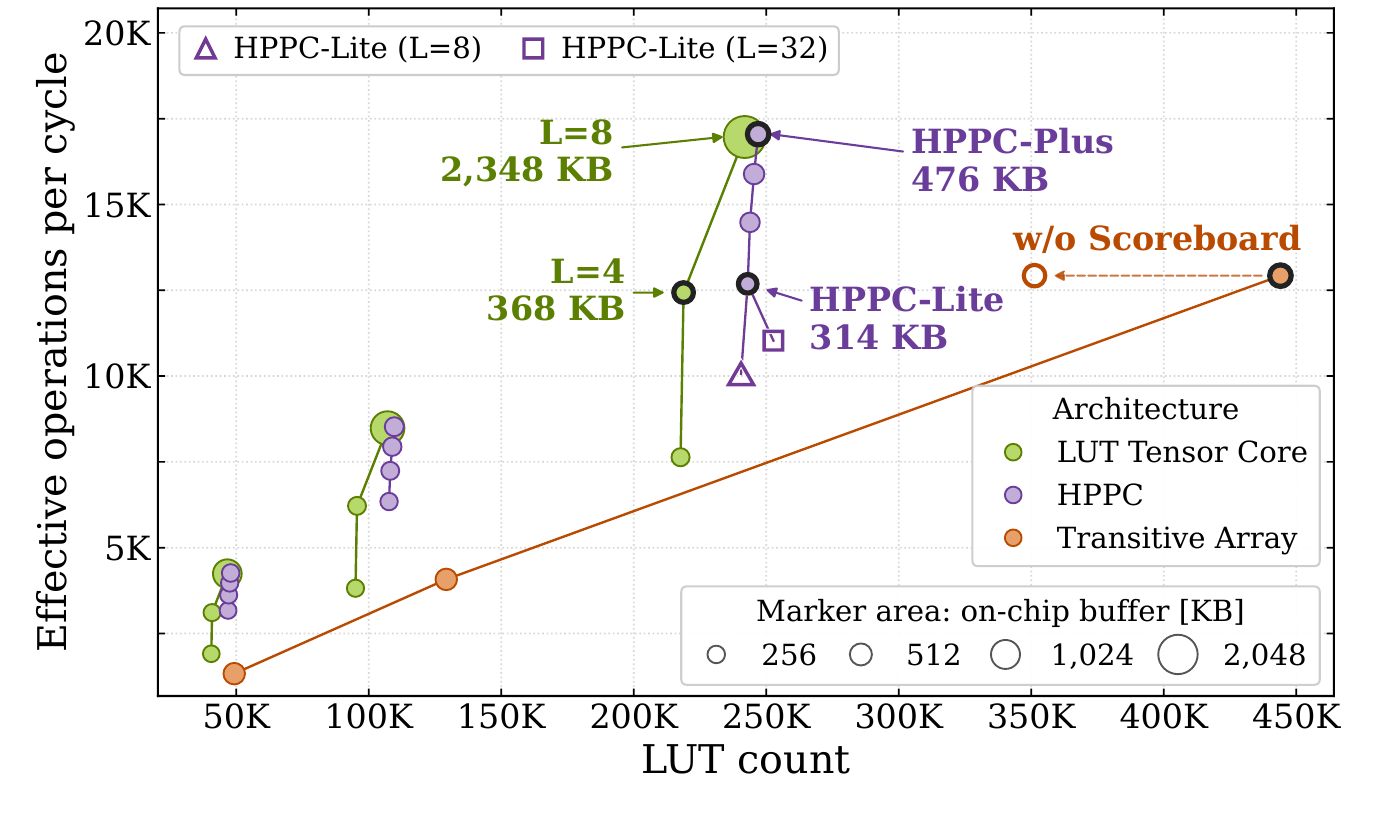}
    \vspace{-2em}
    \caption{LUT count vs. effective operations per cycle. Marker area represents on-chip buffer capacity, and black outlines indicate the Table~\ref{table:resource_power} configurations.}
    \label{fig:lut_vs_perf}
\end{figure}

Figure ~\ref{fig:lut_vs_perf} extends the comparison to a broader
design space by showing LUT count versus estimated effective
throughput, with marker area representing the total on-chip buffer
capacity. For HPPC and LUT Tensor Core, we sweep $\beta$, the
number of parallel sub-tile processing units. For Transitive Array,
the sub-tile width is tied to the parallelism used to process that
sub-tile; we therefore sweep this coupled parameter $T$. Within
each parallelism setting, HPPC varies $N_{\mathrm{pattern}}$ while
maintaining $L=16$, whereas LUT Tensor Core evaluates
$L=\{2,4,8\}$ and selects a Pareto-efficient sub-tile height for
each $L$. We additionally evaluate HPPC-Lite with $L=8$ and
$32$ to examine the impact of reuse-scope width.
The representative configurations in
Table~\ref{table:resource_power} are marked with black outlines.

\begin{table}[t]
    \centering
    \caption{Hardware Resource Breakdown and Scalability of the HPPC-Lite shown in Table~\ref{table:resource_power}.}
    \vspace{-1mm}
    \label{tab:hppc_lut_breakdown}
    \small
    \renewcommand{\arraystretch}{1.08}
    \resizebox{\columnwidth}{!}{%
    \begin{tabular}{@{}lllrc@{}}
        \toprule
        \multicolumn{3}{c}{Component}
            & Share
            & \makecell{Per-Instance\\Scaling} \\
        \midrule

        \multirow{5}{*}{%
            \makecell[l]{HPU\\($\alpha$ instances)}
        }
            & \multirow{3}{*}{%
                \makecell[l]{Sub-HPU\\($\beta$ instances)}
            }
                & Hot Pattern PE Array
                    & 49.95\%
                    & $\mathcal{O}(\gamma)$ \\
                &
                & Lookup Controller
                    & 8.06\%
                    & $\mathcal{O}(1)$ \\
                &
                & Other Control
                    & 1.90\%
                    & $\mathcal{O}(1)$ \\

            \cmidrule(lr){2-5}

            & \multicolumn{2}{l}{Barrel Shifter}
                & 22.78\%
                & $\mathcal{O}(\gamma\beta\log\beta)$ \\

            & \multicolumn{2}{l}{Accumulation Unit}
                & 17.32\%
                & $\mathcal{O}(\beta\gamma)$ \\

        \midrule

        \multicolumn{3}{@{}c}{\textbf{HPPC-Lite Architecture Total LUT Count}}
            & \textbf{100.00\%}
            & $\mathcal{O}(\alpha\gamma\beta\log\beta)$ \\
        \bottomrule
    \end{tabular}%
    }
\end{table}

\begin{figure*}[t]
    \centering
    \includegraphics[width=1.00\linewidth]{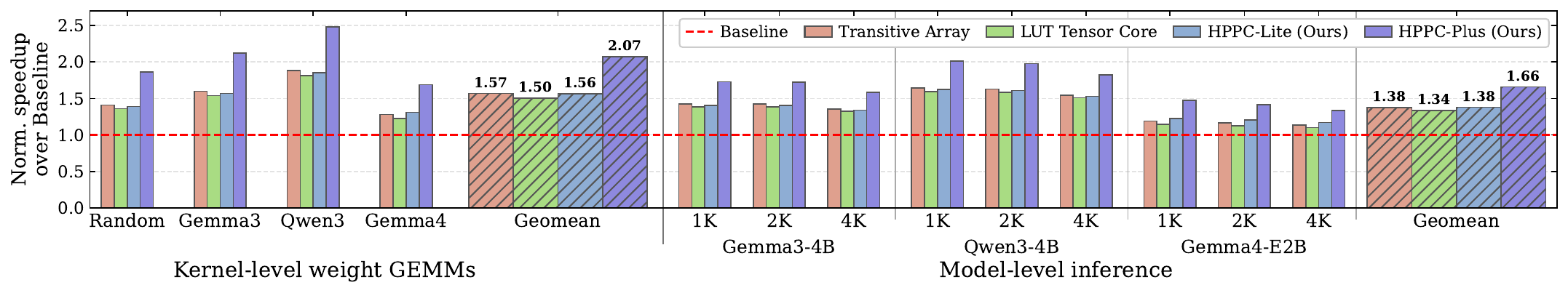}
    \vspace{-2em}
    \caption{Speedup comparisons with prior work.}
    \vspace{-2mm}
    \label{fig:latency}
\end{figure*}

HPPC maintains favorable LUT scalability as $\beta$ increases
because its processing units are connected through a regular
barrel-shifter-based aggregation path. As shown in
Table~\ref{tab:hppc_lut_breakdown}, the Hot Pattern PE Array and
Accumulation Unit account for 67.3\% of the LUT usage, whereas
the Lookup Controller and other control logic account for only
10.0\%. For fixed $\alpha$, its total LUT cost scales as
$\mathcal{O}(\gamma\beta\log\beta)$, with most resources devoted
to useful computation. In contrast, increasing $T$ in Transitive
Array also expands its dependency-routing structures, whose LUT
cost grows approximately as $\mathcal{O}(T^2)$, producing the
steep LUT increase shown in Fig.~\ref{fig:lut_vs_perf}.
Although its comprehensive reuse skips many additions, it sustains
lower utilization than HPPC and allocates only 52.7\% of its
computation core to the PPE and APE arrays in Transitive Array, 14.6 percentage
points below HPPC's compute-resource share. Consequently,
HPPC-Lite achieves throughput within approximately 2\% of
Transitive Array while using 45.3\% fewer LUTs.
Even optimistically removing the Scoreboard reduces
Transitive Array from 444K to 351K LUTs without improving
throughput, still requiring approximately 44\% more LUTs
than HPPC-Lite.

HPPC also offers buffer-efficient performance tuning by
maintaining $L=16$ and varying the retained-pattern budget.
The comparison between HPPC-Lite and LUT Tensor Core with
$L=4$ illustrates why addition reduction alone does not determine
effective throughput. By comprehensively reusing all patterns, the
$L=4$ configuration leaves 22.5\% fewer additions than
HPPC-Lite. However, its narrow reuse scope requires four processing
rounds to cover the same $k$-dimension width. Consequently,
HPPC-Lite sustains 1.32$\times$ higher utilization, achieving
approximately 1.02$\times$ the throughput with 14.7\% less buffer
capacity. Increasing LUT Tensor Core to $L=8$ narrows the
utilization gap and provides more addition reduction, but matching
HPPC-Plus throughput then requires 4.94$\times$ the buffer
capacity (2,348 versus 475.5~KB).
By decoupling the reuse-scope width from the retained-pattern
capacity, HPPC can independently tune the reuse benefit and
cache cost while preserving coarse-grained execution.

The reuse-scope width sweep for HPPC-Lite further illustrates
the trade-off between addition reduction and execution granularity.
Although $L=8$ achieves a lower $R_{\mathrm{rem}}$ as shown in
Fig.~\ref{fig:rule_VS_n_add}, it requires two processing rounds,
incurring additional setup and intermediate-result handling.
Increasing $L$ to 32 does not further reduce the number of
rounds but results in a higher $R_{\mathrm{rem}}$ under the
same pattern budget. Consequently, $L=16$ achieves the highest
effective throughput among the three configurations, with
only minor differences in LUT cost.

\subsubsection{Performance Evaluation} \label{subsub:performance_eval}

Figure~\ref{fig:latency} compares the kernel- and model-level
performance of HPPC with the bit-level sparsity baseline, Transitive Array~\cite{transarray}, and LUT Tensor Core~\cite{LUTCore}, based on cycle-accurate simulation.

For the kernel-level evaluation, we measure full weight-GEMM
execution for the FFN and attention-projection layers of
Gemma3, Qwen3, and Gemma4 E2B~\cite{gemma4-e2b}.
Following~\cite{transarray}, we adopt a representative prefill sequence length of 2048 tokens with a batch size of 1. For each model, speedups are geometrically averaged across all evaluated weight-GEMM kernels. 

Taking the geometric mean of the three model-wise results,
HPPC-Lite and HPPC-Plus achieve speedups of 1.56$\times$
and 2.07$\times$ over the bit-level sparsity baseline,
respectively. HPPC-Lite already matches Transitive Array
within approximately 0.6\% and slightly outperforms
LUT Tensor Core, while achieving an estimated 1.52$\times$
the energy efficiency of the baseline, despite using
the tighter pattern budget. HPPC-Plus further improves
throughput by retaining more hot patterns, achieving
1.32$\times$ and 1.38$\times$ speedups over Transitive
Array and LUT Tensor Core, respectively.

These gains arise not only from HPE's addition reduction, but also
from HPPC's large reuse scope, which avoids fine-grained processing
rounds and sustains high utilization, and its compute-centric hardware
organization, which allocates most logic resources to the PE Array and
Accumulation Unit.
Notably, for Gemma3, synchronization among Sub-HPUs described in Sec.~\ref{subsub:encoded weight and accum} increases execution cycles by only 1.9\% on average. This indicates that the small variation in $R_{\mathrm{rem}}$ across sub-tiles, together with FIFO buffering and processing overlap, helps keep synchronization overhead low.
Similar speedup trends across all three models suggest that the benefit is not tied to the pattern distribution of a particular model.

At the model level, we evaluate prefill inference across
sequence lengths of 1K, 2K, and 4K.
HPPC-Lite and HPPC-Plus achieve geometric-mean
speedups of 1.38$\times$ and 1.66$\times$, respectively,
over the baseline.
HPPC-Plus also achieves speedups of 1.20$\times$ and
1.24$\times$ over Transitive Array and LUT Tensor Core,
respectively.
Although HPPC employs a specialized weight encoding,
its associated memory overhead remains manageable at
the model level.
For Gemma4 E2B, the encoded weights and pattern headers
increase model-level memory traffic to
1.12--1.13$\times$ that of the baseline, with slightly
lower overhead at longer sequences.
The memory footprint increases to 1.13$\times$ that of the
baseline at a sequence length of 4K.
Despite this increase, HPPC-Plus requires an average
bandwidth of 39.43~GB/s to sustain the modeled weight-GEMM
throughput at 4K, well below the 316~GB/s peak bandwidth
of the evaluated Alveo U50.
Together with the fact that its unified-index format
is confined to weights and leaves other operators
unchanged, these results demonstrate the effectiveness
of HPPC-Plus for model-level LLM inference.

\section{Conclusion}

We presented HPE--HPPC, an algorithm--architecture co-design
framework for scalable and tunable selective partial-sum reuse
in bit-sliced GEMM.
HPE constructs and encodes a budgeted set of hot patterns,
while HPPC materializes and reuses their sums through
lightweight direct lookups on a shared datapath.
By decoupling reuse-scope size from pattern-cache capacity,
the framework preserves substantial reuse benefits across
varying hardware budgets, while window-based candidate search
reduces preprocessing cost for wider reuse scopes.
Across the evaluated LLM weight GEMMs, HPPC achieves
geometric-mean speedups of 1.32$\times$ and 1.38$\times$
over Transitive Array and LUT Tensor Core, respectively.

\bibliographystyle{ACM-Reference-Format}
\bibliography{sample-base}
\end{document}